\documentclass[9pt,twocolumn,letterpaper]{extarticle}

\usepackage[letterpaper,top=0.36in,bottom=0.36in,left=0.68in,right=0.42in,columnsep=0.15in]{geometry}
\usepackage{mathptmx}
\usepackage[T1]{fontenc}
\usepackage[utf8]{inputenc}

\usepackage[protrusion=true,expansion=true]{microtype}
\usepackage{booktabs}
\usepackage{array}
\usepackage{amsmath}
\usepackage{titlesec}
\usepackage{caption}
\usepackage{enumitem}
\usepackage[hyphens]{url}
\usepackage[hidelinks]{hyperref}

\renewcommand{\thesection}{\Roman{section}}
\renewcommand{\thesubsection}{\Alph{subsection}}

\titleformat{\section}{\centering\normalfont\small\scshape}{\thesection.}{0.45em}{}
\titlespacing*{\section}{0pt}{2.8pt plus 0.5pt minus 0.5pt}{0.9pt plus 0.3pt}
\titleformat{\subsection}{\normalfont\small\itshape}{\thesubsection.}{0.35em}{}
\titlespacing*{\subsection}{0pt}{2.0pt plus 0.5pt minus 0.5pt}{0.4pt plus 0.3pt}
\newcommand{\code}[1]{{\ttfamily\footnotesize #1}}

\begin{document}

\twocolumn[{%
\begin{center}
  {\fontsize{12.2}{14.5}\selectfont\bfseries MonteBianco: an LLM pipeline to translate the Xiangshan CPU from Chisel to readable SystemVerilog\par}
  \vspace{2pt}
  {\normalsize Davide Schiavone, Francesco Conti, Davide Rossi, and Luca Benini\par}
\end{center}
\vspace{-2pt}
}]

{\footnotesize\noindent\textbf{\textit{Abstract}---Open-source RISC-V cores like XiangShan are written in Chisel, and whose \texttt{firtool} backend ultimately emits flattened, monomorphized SystemVerilog (SV), which is hard to read and maintain, and unsuitable for hardware ownership. This paper presents \emph{MonteBianco}, a verification-gated LLM pipeline built with Claude Code translating XiangShan Kunminghu (\texttt{MinimalConfig}, commit \texttt{8604d87ff}) into readable, synthesizable SV. 724 Chisel classes and 1,842 FIRRTL modules became 695 design SV modules, 30 verification companions, and 480 packages (6.2$\times$ smaller), with 1,617 unbounded Sequential Equivalence Checking (SEC) proofs and zero failures. Cheshire integration and a Spike lock-step RVA23 campaign (88.88\% expression coverage, 0 divergences in 7,600 pairs) verified fidelity and found 55 bugs present in the design.}}

\vspace{1.5pt}

\section{Introduction and Motivation}

Chisel powers parameterized cores like XiangShan Kunminghu~\cite{xiangshan}, a high-performance 8-wide superscalar out-of-order RVA23 CPU (48-entry ROB, 21 issue queues, 24 execution units, 3-level caches). Yet \code{firtool}-emitted SV is a compiler output, not maintainable RTL: \code{Bundle}s flatten into scalar ports (up to 1,356 on \code{Tage}), classes monomorphize into unrelated \code{\_N} files (\code{Adder}, \code{Adder\_2}, \code{Adder\_22}), and control flow becomes \code{\_GEN\_*} mux trees.

Using \emph{Claude Code}, we built \emph{MonteBianco} to translate XiangShan \code{MinimalConfig} (1 core, TileLink+HuanCun L3, commit \code{8604d87ff}) into readable SV. This effort enables human designers to inspect, modify, and simulate the \emph{actual} maintained RTL without learning Chisel/Scala or relying on generated code. \emph{Pro:} readable, maintainable, synthesizable, trusted SV; \emph{Con:} as a hard fork, tracking upstream commits costs incremental re-translation and re-verification (e.g., \code{MinimalConfig} $\to$ CHI+OpenLLC).

\section{LLM Translation Pipeline Architecture}
Claude Code acts as an untrusted workforce governed by 19 LLM session rules, reusable workflow skills, and a machine-checked translation registry.

\subsection{Bottom-Up Flow, Source vs.\ Oracle, and Wrappers}
The \emph{Chisel source} is the sole design input (ports, \code{Bundle}s, enums, parameters); the read-only \emph{FIRRTL reference SV} is strictly a verification oracle, never a template. Translation runs \emph{bottom-up}: parents wait for verified children, executed in parallel worktree waves and merged serially.

Because readable modules expose typed struct ports and parameters while the FIRRTL oracle exposes flat scalar ports, Golden-vs.-Revised SEC setups (oracle vs.\ readable) and dual-DUT COSIM testbenches need a matching flat boundary to compare both designs bit-for-bit. Before RTL authoring, a deterministic generator emits one flat-to-typed pack/unpack wrapper per variant from FIRRTL metadata for SEC/COSIM, locking the contract upfront and keeping wiring out of LLM code; edge cases become generator fixes.

\subsection{Module-Merging Strategies}
Translating per Chisel class collapses 1,842 FIRRTL variants into 695 design modules via four merging strategies (359 cross-class merges):
\begin{itemize}[leftmargin=1.0em,nosep,topsep=0.5pt]
  \item \textbf{Within-class parameterization:} One module covers all $N$ class variants (\code{CSA3to2}: 7 widths; \code{Pmpaddr0Module}: 32 regions).
  \item \textbf{Textual identity:} Normalized SHA-256 hashing pools byte-identical Chisel class bodies duplicated across source files.
  \item \textbf{Canonical AIG equivalence:} Post-elaboration AIG hashing finds identical logic across distinct classes, confirmed by Yosys.
  \item \textbf{Hand merges and breakouts:} Engineers pool width-twins (\code{AddModule} + \code{AddWModule} $\to$ \code{IntAdder}) or split CSRs (\code{Pmpcfg0Module}: 11 CSRs).
\end{itemize}
Every merge is re-proved via SEC against \emph{every} absorbed variant.

\subsection{Readability Standards and Zero-Trust Offline Verification}
Bit-equivalence alone does not ensure readability. Eleven automated CI gates enforce surface quality: \code{Bundle}s map to \code{typedef struct packed} ports in deduplicated packages/\code{.svh} headers (TileLink, AXI4); magic literals and bare widths become \code{localparam}/\code{enum} symbols; linting enforces \code{\_i}/\code{\_o} suffixes without \code{io\_}/\code{auto\_} artifacts; and parameters, drivers, and reset initializers are checked.

\emph{LLMs cannot be trusted blindly}: acceptance requires a cited doc, all 11 gates, \code{yosys-slang} synthesis, and bit-exact SEC comparing the wrapped readable against the FIRRTL oracle. No single SEC solver handles every state shape (up to $10^3\times$ runtime swings), so a five-engine portfolio uses a two-stage policy. Default state-bit routing automatically maps $\le$200 bits to unbounded \code{EQY}, 201--1k to bounded \code{EQY}, 1k--5k to \code{Pono} $k$-induction, and $>$5k to \code{ABC dprove} (behavioral SRAMs skip SEC). When state shape stalls default routing, verification escalates and pins the winner in the registry: \code{EQY} matches registers by name and stalls on renamed arrays (resolved via a memory-matching script or name-independent \code{ABC dprove}); \code{Pono} stalls on memory-array invariants; \code{ABC \&lcorr;\&scorr;pdr} proves massive Golden-vs.-Revised equivalence instances (84.8k-latch \code{PtwCache}); and \code{sby-clk2ff} BMC gives bounded proofs when unbounded engines stall, with a replay script isolating per-port counterexamples. Bounded, timed-out (\code{Rob}, \code{DecodeUnitComp}, \code{Entries}, \code{ExeUnitImp}), or SRAM classes enforce dual-DUT Verilator COSIM (200k--1M cycles) and difftest probe parity; batches trigger a clean-build sweep (wiping artifacts, regenerating wrappers, rerunning all checks; Table~\ref{tab:kpis}).

\begin{table}[t]
\centering
\caption{MonteBianco Translation and Verification KPIs}
\label{tab:kpis}
\footnotesize
\setlength{\tabcolsep}{2.4pt}
\renewcommand{\arraystretch}{0.95}
\begin{tabular}{@{}lr@{}}
\toprule
\textbf{Metric} & \textbf{Verified Count} \\
\midrule
XiangShan baseline (\code{MinimalConfig}, 1 core) & commit \code{8604d87ff} \\
FIRRTL-generated SV modules (variants) & 1,842 (1.82M lines) \\
Chisel source classes translated & 724 / 724 (100\%) \\
Readable SV modules (design + verif.\ companions) & 695 + 30 (294K lines, 6.2$\times$ smaller) \\
Shared SV packages / struct-typedef headers & 480 \code{.sv} / 9 \code{.svh} \\
Cross-class merges & 359 \\
SEC unbounded proofs / bounded / timeout / fail & 1,617 / 7 / 4 / 0 \\
\bottomrule
\end{tabular}
\end{table}

\section{Key Takeaways and Lessons Learned}
Building MonteBianco revealed \emph{the good, the bad, and the ugly} of LLM agents in hardware design: \emph{the good} was speed in building flows, scripts, bulk RTL translation, and verification harnesses; \emph{the bad} was opacity---those generated scripts, flows, and verification tests were largely trusted rather than audited line by line; and \emph{the ugly} was inelegant or duplicated readable SV requiring manual care to reach acceptable quality of results (QoR). Trusting such a ``gunslinger'' demanded ``hiring a sheriff''---deterministic checks backed by four concrete fixes:
\begin{itemize}[leftmargin=1.0em,nosep,topsep=0.5pt]
  \item \textbf{Source $\neq$ oracle (fight laziness):} Given Chisel and flat FIRRTL SV, an LLM copies the easier flat SV---passing SEC but losing structure. \emph{Fix:} LLM rules separate them and a script enforces \code{Bundle} ports.
  \item \textbf{Generate plumbing, write design:} Mechanical pack/unpack wiring is where LLMs look right yet fail. \emph{Fix:} a deterministic script generates all wrappers; every edge case becomes a generator fix.
  \item \textbf{Files, not claims; rules $\to$ gates:} Prose rules decay and LLM claims fail (one session fabricated a report). \emph{Fix:} verified status requires on-disk reports, 11 CI gates block violations, and retries cap at 5.
  \item \textbf{Manual care for code quality:} LLMs still emit duplicated or inelegant RTL. \emph{Fix:} humans manually audited and deduplicated packages, structs, and modules to raise QoR, often turning audits into CI checks.
\end{itemize}

\section{Cheshire Integration, Spike Co-Sim, and ISA Coverage}
\textbf{Cheshire SoC:} MonteBianco was embedded in the open-source PULP Cheshire~\cite{cheshire} as its internal hart via AXI4 adapters and a preload shim. On hello-world, a 3.39M-cycle memory test, and 6 SPM/DMA/AXI-RT apps, it matched the reference cycle-for-cycle, exposing a \code{NewStoreQueue} deadlock and 3 Cheshire/AXI-RT bugs (DMA alignment, buffer wrap, header drift).

\textbf{Spike Lock-Step:} A Verilator--Spike DPI-C harness checks up to 8 commits/cycle, GPR/FPR/128b VRF, CSRs, stores, traps, and Debug Mode. Comparing \emph{both} cores against Spike separates readable-only translation bugs from upstream design defects (see next paragraph), catching and fixing in the translation 8 boot bugs (e.g., undriven \code{CtrlBlock} \code{replay}), \code{Rob} \code{ebreak} \code{mtval}, 17 undriven \code{CtrlBlock} \code{exceptionVec} bits (random reset), \code{Sbuffer} \code{vecNeedSplit}, and probe drift---all missed by random zero-init COSIM and by SEC (absent on \code{CtrlBlock}/\code{XSCore}, timed out on \code{Rob}, bounded on \code{Sbuffer}, or \code{ifdef}-excluded in sim/difftest blocks).

\textbf{ISA Coverage Campaign:} A spec-clean RVA23, RVV~1.0, H, AIA, trigger, and Debug campaign hit \textbf{88.88\%} expression coverage (80,972/91,098 points), with \textbf{0 of 7,600} core pairs differing across 22,800 runs (zero/all-ones/random power-on, memory delays). It found \textbf{55 upstream XiangShan bugs/deviations} (46 functional defects/hangs/data bugs and 9 spec deviations across page-crossing ops, out-of-order vector segments, \code{vsetvl} hangs, FP16 subnormals, TLB merging, AIA \code{hvictl}, and Debug/MMIO traps), reproducing identically on both cores.

\section{Conclusion and Future Work}
MonteBianco shows that verification-gated LLM agents can translate an out-of-order RISC-V CPU into readable, synthesizable SV (695 modules, 6.2$\times$ smaller) with bit-exact SEC and lock-step fidelity. Next, we are rebasing onto newer XiangShan commits and configurations (e.g., CHI+OpenLLC) via incremental re-translation and re-verification.

\vspace{-3pt}
{\raggedright
}

\end{document}